\documentclass[letterpaper]{article} 
\usepackage{aaai2027}  
\usepackage[hyphens]{url}  
\usepackage{graphicx} 
\usepackage{natbib}  
\usepackage{caption} 
\usepackage{booktabs}
\usepackage{multirow}
\usepackage{amsmath}
\usepackage{amssymb}
\title{Reconstruct as It Arrives: Additive Fusion for Anytime Tomographic Imaging}
\author{
    Yuchen Yuan,
    Hanhan Wu,
    Lei Yang
}
\affiliations{
    George Mason University, Fairfax, Virginia, USA\\
    \{yyuan21, hwu28, lyang29\}@gmu.edu
}

\begin{document}
\maketitle

\begin{abstract}
In distributed tomographic sensing, measurements reach the reconstruction model as packets over slow, lossy links, out of order or not at all. Learned reconstruction, however, expects the complete measurement: it must either wait for the slowest packet or run on an input it cannot interpret. We propose the additive canvas, which maps each packet, independently of all others, to a contribution on a fixed-size canvas aligned with the image and keeps their sum as its state. Every set of arrived packets therefore yields an image, and training makes that image improve as packets arrive, so reconstruction becomes anytime. The update rule alone supplies the streaming properties: a packet is absorbed at constant cost, a corrupt one whose payload is kept is removed exactly by subtraction, and neither the state, the cost of an image, nor the fusion network's parameters grow with the number of sensor nodes. Additive states without an image layout share these properties but trail the canvas by 5 to 9\,dB on photoacoustic tomography (PAT), so the quality comes from placing evidence where it belongs in the image. On seismic tomography and PAT, the canvas matches or exceeds attention fusion at every arrival fraction and random loss rate tested, whether attention is trained on complete data or on the same partial arrivals. On PAT it leads the latter by 2.8\,dB with every packet received and by 4.2\,dB under measurement noise, and from each node's first packet, an eighth of the data, it already exceeds both attention models given every packet. Because an image always exists, one threshold on how much it still changes decides when to deliver it and when late packets warrant updates.
\end{abstract}

\begin{links}
\link{Code}{https://github.com/TheYuchen/anytime-canvas}
\link{Project page}{https://theyuchen.github.io/anytime-canvas}
\end{links}

\noindent\textit{This is the extended version of the paper of the same title to appear in the Proceedings of the AAAI Conference on Artificial Intelligence (AAAI-27). The main text follows the proceedings paper; the appendix after the references adds implementation details and supplementary results.}

\section{Introduction}
\label{sec:intro}

Tomographic imaging, which reconstructs an interior from waves recorded on its boundary, is becoming distributed. Underwater sensor networks report over acoustic links that carry hundreds of bits per second and routinely lose packets \citep{akyildiz2005underwater,freitag2005whoi,caiti2012underwater}, and terrestrial sensor networks report over duty-cycled low-power radio \citep{adelantado2017understanding}. Over such links, measurements reach the reconstruction model as a stream of packets that may arrive out of order or go missing.

Learned reconstruction, meanwhile, is built for complete data. Encoder--decoder networks for seismic full-waveform inversion (FWI) map full multi-source waveform gathers to subsurface velocity images \citep{wu2020inversionnet,zhang2020data,deng2022openfwi}, and deep models for photoacoustic tomography (PAT) correct or replace the inverse operator for a fixed transducer arrangement \citep{hauptmann2018model,hauptmann2020deep}. The complete measurement goes in and one image comes out.

\begin{figure*}[t]
\centering
\includegraphics[width=\textwidth]{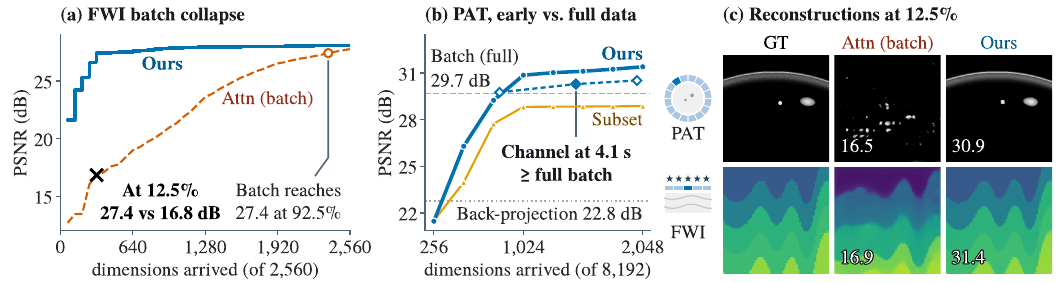}
\caption{Streaming arrival breaks batch inference, while the additive canvas renders a valid image at every arrival set. (a)~FWI: attention trained on complete data collapses mid-stream ($\times$) and reaches the canvas's 12.5\% score only at 92.5\% ($\circ$). (b)~PAT: from 12.5\% arrival the canvas exceeds both attention baselines at full arrival. Diamonds: the canvas on arrival sets of the simulated channel at 2.0, 4.1, and 6.1\,s, placed at the mean data arrived by then. The median wait for all packets is 66\,s. (c)~Reconstructions at 12.5\% arrival (per-sample PSNR, dB). Between (b) and (c): the PAT transducer ring and the FWI receiver line, one node highlighted. Curves other than the diamonds follow round-robin arrival and average three realizations; x-axes count latent dimensions, 64 per packet.}
\label{fig:hero}
\end{figure*}

Given a stream, such a model has two options, and both are costly. It can wait for the last packet, but the slowest link sets that moment, so the wait grows with the array: on a simulated underwater channel with the parameters of deployed modems, the median time to the last packet grows from 66\,s to 106\,s as the array grows from 16 to 1{,}024 nodes. The first eighth of the packets, by contrast, arrives in a median 4.1\,s at every array size, because every node sends over its own link at the same time.  Or it can run on whatever has arrived, which it was never trained to interpret: at 12.5\% arrival on FWI, a model trained on complete data returns an image whose structure is wrong, not a blurred version of the right one (Figure~\ref{fig:hero}a,c). What is missing is an anytime reconstructor: one that returns an image from whatever has arrived and improves as more arrives, at a cost that does not climb with the number of nodes. Such a reconstructor can also judge when enough has arrived: the last minute of waiting improves the image least, and how much data suffices varies with scene and channel. Existing anytime inference \citep{zilberstein1996using} trades computation for accuracy with the whole input in hand; here the scarce resource is the observation.

The closest prior system is our earlier work \citep{yuan2026two}. It builds on split computing, in which devices send intermediate features instead of raw measurements \citep{shi2016edge,kang2017neurosurgeon,matsubara2022split}, and applies it to many nodes. Each node encodes its measurement into a compact latent, and a fusion center combines the latents of all nodes by joint attention, in which every output is computed from all arrived latents together. This fusion still runs when nodes are missing, but image quality suffers. Training such a fusion on random partial inputs, which we call subset training, recovers much of the lost quality. In either case, every new image requires a fresh joint decode of all stored latents, even when only one packet has arrived since the last, so the cost per image grows with the array. Both of our attention baselines follow this centralized joint-attention design; what we change is the fusion itself, keeping the per-node encoders unchanged.

We replace joint attention with addition, on a state laid out like the output image. Each packet, one slice of one node's latent, is mapped independently of all other packets to a contribution on a fixed-size spatial canvas. The state is the sum of the contributions that have arrived, and a renderer turns it into an image whenever one is requested, so between two requests the receiver only adds the new packet's contribution. Because the state is a sum, it is defined for any set of arrived packets, in any order, and a bad packet whose payload was kept is removed by subtracting its term. Because the sum lives on a fixed-size grid, absorbing a packet, holding the state, and rendering an image cost the same for any number of nodes. And because the grid is aligned with the image, each packet's evidence lands where it bears on the image, which is where the quality comes from.

These properties cost no final quality. With every packet received, the canvas matches subset-trained attention on FWI with a 30\% smaller fusion network and leads both attention baselines on PAT by more than 2\,dB. Its early images are already usable: on FWI it leads subset-trained attention by 3.7\,dB at 5\% arrival. On PAT, because each node's first packet summarizes all of its sensors, one packet from every node, an eighth of the data, already lets the canvas exceed both baselines given every packet; on the simulated channel, whose arrivals are uneven, it does so 4.1\,s into the stream, long before any sample's stream is complete.

This paper makes three contributions.
\begin{itemize}
\item \textbf{Problem.} We formalize anytime reconstruction along the observation axis: a valid image for every set of arrived packets, expected quality that rises as packets arrive, and per-packet work and state that do not grow with the array.
\item \textbf{Architecture.} We introduce the additive canvas, whose streaming properties (constant-time absorption, exact revocation of retained packets, a fixed-size state, and fusion parameters independent of the node count) follow directly from its update rule rather than from training.
\item \textbf{Attribution.} Comparing it with attention fusion trained on the same arrivals, and with additive states that share the update rule but not the image layout, we show that the training protocol prevents the collapse under missing data while the image-aligned state sets the quality.
\end{itemize}

\section{Related Work}

\paragraph{Learned tomographic reconstruction.}
Learned tomographic solvers map a complete measurement set to an image in one pass. Examples include encoder--decoder and physics-in-the-loop networks for FWI \citep{wu2020inversionnet,yang2019deep,zhang2020data,jin2022unsupervised}, unrolled and learned-correction networks for PAT \citep{hauptmann2018model,ozdemir2023oadat,hauptmann2020deep}, and post-processing or learned iteration across inverse imaging \citep{jin2017deep,adler2018learned,yang2016deep,zhang2018ista}. Limited-angle, sparse, and trace-dropping variants still fix the measurement set before inference begins \citep{wurfl2018deep,davoudi2019deep,zhu2023fourierdeeponet}, and synchrotron streaming assumes sequential, lossless arrival \citep{nikitin2022realtime}.

\paragraph{Set functions and grid fusion.}
Permutation-invariant set architectures include the sum decomposition of Deep Sets \citep{zaheer2017deep}, max-pooled point features \citep{qi2017pointnet}, and attention aggregation \citep{lee2019set,yang2020robust}; mini-batch consistent encoders combine the encodings of subsets processed separately \citep{andreis2021minibatch}. Several methods accumulate observations on a grid. Convolutional conditional neural processes \citep{gordon2020convolutional}, building on conditional neural processes \citep{garnelo2018conditional}, sum a signal channel and a density channel, and bird's-eye-view splatting fuses a synchronized camera rig in one pass \citep{philion2020lift}. Volumetric fusion integrates range images into a voxel grid \citep{curless1996volumetric}; RoutedFusion updates such a grid online with learned local fusion \citep{weder2020routedfusion}, and TransformerFusion with attention over the views of each location \citep{bozic2021transformerfusion}. All of these place an observation by a kernel or by known camera geometry. Our packets are slices of learned latents and carry no such placement: a PAT transducer records waves from vessels at many depths, so its position tells where a wave was recorded, not where it came from. The canvas therefore learns where each contribution lands from the packet's content and node position, and since contributions do not depend on the other packets, the sum is free of order and a retained packet can be subtracted. Perceiver latents are fixed-size but recomputed whenever the input changes \citep{jaegle2021perceiver,jaegle2022perceiver}. Linear attention keeps running sums of keyed values with no spatial index and reads them through queries \citep{katharopoulos2020transformers}; the canvas keeps its sums on a grid indexed by image position. The canvas shares its additive update with information-form decentralized estimation \citep{grime1994data}, but learns both the contributions and the renderer that turns their sum into an image.

\paragraph{Anytime inference and progressive coding.}
Anytime algorithms return an answer whenever interrupted and improve with time \citep{zilberstein1996using}. Deep networks realize this on the computation axis, trading depth, width, or embedding dimension for latency with the full input available \citep{teerapittayanon2016branchynet,huang2018multiscale,hu2019learning,kusupati2022matryoshka}. Progressive coding decodes an image from every bitstream prefix \citep{shapiro1993embedded,said1996new} or from any subset of descriptions \citep{goyal2001multiple}, for generic sources. Online radio-interferometric imaging assimilates visibilities as they arrive, running proximal iterations over the running estimate at each arrival \citep{cai2019online}. The canvas instead builds anytime behavior along the observation axis into the learned reconstruction operator, so that each arrival is a single addition to a fixed-size state.

\section{Streaming Tomographic Reconstruction}
\label{sec:problem}

We consider $N$ sensor nodes, each a group of sensors that share one
link, observing a common scene. Node $j$
encodes its observation, with no access to any other node, into a
latent $z_j \in \mathbb{R}^{d}$ with $d = 512$. For transmission, $z_j$ is
cut into $S = 8$ uniform \emph{slices} $z_j[1], \dots, z_j[S]$ of
$d/S = 64$ dimensions each, so that a latent travels as several
descriptions, which training on partial arrivals makes useful on their
own, rather than as one indivisible unit \citep{goyal2001multiple}. The unit of transmission is a
\emph{packet}: the pair $(j,s)$ carrying slice $z_j[s]$.
We measure transmitted volume in latent dimensions (64 per
packet). Because each slice summarizes all of a node's sensors, an
arrival fraction counts transmitted data rather than acquired
channels; transmission is the bottleneck we address.

The fusion center holds an \emph{arrival set}
$A \subseteq [N] \times [S]$, the packets delivered so far. Lossy
links, retransmissions, and reordering make $A$ an arbitrary evolving
subset. A streaming reconstructor $f$ maps the arrival set and its
payloads to an estimate $\hat{x}_A$. The batch paradigm evaluates $f$
only at $A = [N] \times [S]$; streaming requires $f$ on every subset.
We require three properties: \emph{validity}, a reconstruction for
every $A$ including the empty set; \emph{anytime improvement}, quality
that increases with $|A|$ in expectation; and \emph{bounded per-packet
work}, absorption cost and retained state independent of~$N$.

We model how $A$ evolves with two arrival protocols and a channel simulation. Under
\emph{independent loss}, each packet is dropped independently with
probability $p$, at rates within the loss regimes reported for
underwater acoustic telemetry \citep{freitag2005whoi,caiti2012underwater}
and long-range low-power radio \citep{adelantado2017understanding}.
Under \emph{round-robin arrival}, nodes send their slices in turn, so
the set fills one slice index at a time across the array in random
node order; sweeping the arrived count traces the anytime trajectory.
\emph{Structured patterns}, such as an arc of nodes that never
reports, are not sampled by these protocols and are studied
separately. Arrival times come from a channel
simulation with the parameters of deployed acoustic modems
\citep{freitag2005whoi,caiti2012underwater}: each node sends its
packets in sequence over its own link at 500\,bps, as 128-byte packets
(64 dimensions at 16 bits), with 20\% packet loss and retransmission after 10\,s.

\section{Additive Canvas}
\label{sec:method}

\begin{figure*}[t]
\centering
\includegraphics[width=\textwidth]{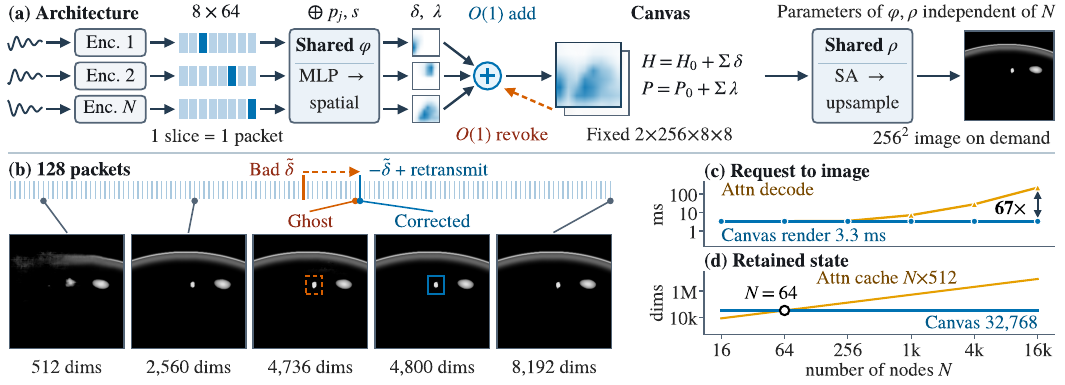}
\caption{(a)~Architecture: per-node encoders; one $\varphi$, shared
across nodes and slices, maps each packet to a contribution $\delta$
with weight $\lambda$, summed on the canvas pair
$(H, P)$; one shared $\rho$ renders; the $\delta$ maps shown come from
the trained model. (b)~One streaming session:
growth, a corrupted packet's ghost, its removal by subtraction and
retransmission, and a final state matching a clean session. (c)~Time from an image request
to the image, measured up to $N{=}16{,}384$ (PAT architecture, synthetic latents, A100, batch size one): one render of the canvas against
a decode of all cached latents for attention; the canvas also computes
each packet's contribution as it arrives (0.74\,ms). (d)~Retained state: the
attention cache grows as $N{\times}512$ and crosses the fixed canvas
at $N{=}64$.}
\label{fig:method_cost}
\end{figure*}

We keep the per-node encoder design of our earlier system \citep{yuan2026two} and replace only the fusion stage (Figure~\ref{fig:method_cost}a). A shared network
$\varphi$ maps each arriving slice to a \emph{contribution}
$\delta_{j,s} \in \mathbb{R}^{C \times h \times w}$, a feature map on
a fixed low-resolution grid that the renderer, after letting cells
exchange context, upsamples convolutionally to the image, so each
grid cell sits over a fixed image region. Besides
the slice, $\varphi$ reads a sinusoidal code $p_j$ of the
node position \citep{vaswani2017attention} and a learned embedding of
the slice index $s$, so identical slices from different nodes land in different regions. Arrived contributions add up on a
\emph{canvas}:
\begin{equation}
H_A \;=\; H_0 + \sum_{(j,s) \in A} \delta_{j,s},
\qquad
\delta_{j,s} = \varphi\!\left(z_j[s],\, p_j,\, s\right),
\label{eq:canvas}
\end{equation}
where $H_0$ is a learned prior canvas for $A = \varnothing$. Because
addition commutes, $H_A$ depends on $A$ as a set, not on the order of
delivery. Concretely, $\varphi$ outputs a bounded content map $\mu$ and
a weight map $\lambda > 0$ of the same shape (a softplus output), and
the contribution is their product $\delta = \lambda\mu$. The weight is
computed from the packet alone and sets how much the packet counts in
each cell; the weights are summed onto a companion canvas
$P_A = P_0 + \sum_A \lambda_{j,s}$ with learned $P_0 \geq 0.05$. The renderer $\rho$ reads the ratio $H_A / P_A$ together with
$P_A$: $\hat{x}_A = \rho(H_A/P_A, P_A)$. Apart from the priors, the
ratio is a $\lambda$-weighted average of the contents, so it keeps
the same range however many packets have arrived, and $P_A$ tells
$\rho$ how much evidence each cell has accumulated. In both tasks, $\varphi$
lifts the slice and its embeddings to the grid with fully connected
layers followed by convolutions, and $\rho$ applies self-attention
across the canvas cells before upsampling convolutionally to the image
resolution. Since $\rho$ attends only within the fixed-size canvas,
its cost is the same for every $N$ and every arrival set.

Absorption leaves existing contributions unchanged, and a packet later
found invalid is removed by subtraction:
\begin{equation}
H_{A \cup \{(j,s)\}} \;=\; H_A + \delta_{j,s},
\qquad
H_{A \setminus \{(j,s)\}} \;=\; H_A - \delta_{j,s},
\label{eq:update}
\end{equation}
for $(j,s) \notin A$ and $(j,s) \in A$, and $P$ likewise with
$\lambda_{j,s}$.

\paragraph{Why addition on an image-aligned grid.}
Of the three requirements, structure guarantees validity and
bounded per-packet work; anytime improvement comes from training on
partial arrivals. A sum of independently computed terms is defined for every arrival
set and lets any term be removed, while a fixed-size grid bounds
per-packet work and state. Image alignment supplies the addressing:
$\varphi$ only has to learn where a contribution lands, and the
renderer reads it in place, an advantage the ablations quantify.
The four streaming properties of Figure~\ref{fig:method_cost}a--d follow
from the fixed-size sums and shared networks.

\paragraph{Constant-time absorption.}
A packet costs one $\varphi$ evaluation and one
addition, whatever $N$ and $|A|$ (Figure~\ref{fig:method_cost}a,c).

\begin{figure*}[t]
\centering
\includegraphics[width=\textwidth]{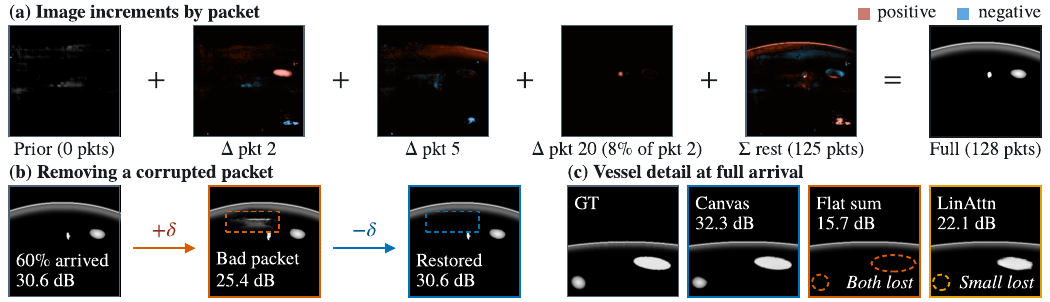}
\caption{(a)~Successive renders of one PAT reconstruction, shown
as the prior render plus the change each arrival makes to it (red positive, blue negative); packet 20's mean absolute change is 8\% of packet 2's. (b)~A wrong packet leaves a ghost (dashed box);
subtracting its $\delta$ restores the clean reconstruction. (c)~The
same additive update in a compact state, at full arrival: flat sum
pooling keeps the skin line but loses both vessels, and the
matched-budget linear-attention state keeps only the larger vessel
(insets: per-sample PSNR).}
\label{fig:algebra}
\end{figure*}

\paragraph{Exact revocation.}
The subtraction in Eq.~\ref{eq:update} removes a packet's entire
influence at the same constant cost, and exactly, because neither
$\delta_{j,s}$ nor $\lambda_{j,s}$ depended on which other packets
had arrived. It needs the packet's 64-dimensional payload, from which
both are recomputed, so revocation is exact for every packet whose
payload is kept. Keeping payloads trades memory for
how far back revocation reaches: on PAT, a window of the last 16
packets adds 3\% to the state and keeps it fixed, while keeping every payload adds 25\% at 16 nodes and grows as $N \times 512$, like an attention cache. Joint attention offers no such
per-packet terms, since its intermediate representations change with
the arrival set. Figure~\ref{fig:algebra}a,b follows one reconstruction packet by packet, through a wrong packet and its removal.

\paragraph{Fixed-size state.}
Between packets the fusion state is $(H, P)$: in the photoacoustic
model, two canvases of $256 \times 8 \times 8$, $32{,}768$ dimensions
in total. On FWI the two canvases are $256 \times 7 \times 7$, joined by a
$3 \times 7 \times 7$ arrival map, the fraction of slices arrived per canvas column, which $\rho$ also reads and which is updated by addition.
The state has the same size for any $N$, $|A|$, and arrival order.
Joint attention must instead keep every arrived latent, so its cache grows as $N \times 512$ and passes the canvas at $N{=}64$ (Figure~\ref{fig:method_cost}d).

\paragraph{Node-count-independent fusion parameters.}
No weight in $\varphi$ or $\rho$ scales with $N$: node identity enters
only through the fixed sinusoidal code $p_j$, whereas the attention
baseline on PAT learns an embedding for each node slot. The per-node
encoders, one per node and not shared, grow with $N$ in the same way
for every fusion we compare.

\paragraph{Training.}
Every training step supervises the same network under three arrival
states, the full set and two partial sets, and sums the per-state
losses. Each partial set is drawn, with equal probability, either as a
prefix of random length on every node independently or by keeping
each packet independently with a probability drawn uniformly from
$[0.3, 0.8]$. The first models links that are cut off after different numbers of
slices, the second random packet loss.
Subset-trained attention sees the same
distribution. Like our earlier system, it reads one token per node; for streaming we
zero-fill absent slices, without a mask, and add a node embedding
(learned on PAT, sinusoidal on FWI) that keeps silent nodes identifiable.
The two subset-trained models thus differ only in how they fuse.
Layer specifications, losses, and schedules are in
Appendix~\ref{app:models}.

\section{Experiments}
\label{sec:experiments}

The experiments ask four questions in turn: whether streaming costs
reconstruction quality, what an image at every moment costs and makes possible, which part of the design the quality comes from, and how
the canvas behaves on structured outages and corrupted
measurements.

\subsection{Setup}
\label{sec:setup}

\paragraph{Tasks.}
FWI uses the CurveVel-A family of OpenFWI \citep{deng2022openfwi}:
five contiguous 14-receiver nodes partition the 70-receiver line,
each encoding its traces across all sources, and the target is a
$70{\times}70$ velocity field. PAT uses the simulated cylinders dataset (SCD) of OADAT
\citep{ozdemir2023oadat}: a virtual ring of 1{,}024 transducers in
16 nodes of 64, and the target is a $256{\times}256$ initial-pressure
image. Each FWI sample carries 40 packets (2{,}560 dimensions) and
each PAT sample 128 (8{,}192). FWI carries the small-array
experiments, and PAT the scale analyses.

\paragraph{Models.}
We train all three models end to end with the same per-node encoder
architecture. Batch-trained attention follows the
centralized joint-attention design of our earlier system
\citep{yuan2026two}, with spatial queries attending to the node
latents, and is trained in our pipeline on complete observations.
Subset-trained attention trains the same fusion on random packet
subsets with zero filling. The additive canvas replaces the fusion
with ours and is trained on the same distribution of arrival sets. Two additive-state ablations follow below: flat sum pooling and linear attention at matched state budget.  Fusion-network size is matched on
PAT (33.6M versus 33.3M); on FWI ours is 30\% smaller (30.4M versus
42.8M). Each model trains at its best learning rate and sees the same test
arrivals.

\paragraph{Protocol.}
Table~\ref{tab:main} and Figures~\ref{fig:hero}, \ref{fig:stress}, and \ref{fig:earlystop}c use the full held-out test
split of each benchmark (6{,}000 FWI and 5{,}000 PAT samples), with
stochastic conditions averaged over three arrival realizations shared
across models. Alongside PSNR we report LPIPS
\citep{zhang2018unreasonable} and a frozen downstream segmenter. Back-projection
\citep{ozdemir2023oadat} anchors PAT at 22.8\,dB from full data.

\subsection{Streaming Quality}
\label{sec:streaming_quality}

\begin{table}[t]
\centering
\setlength{\tabcolsep}{1.7pt}
\small
\begin{tabular}{llccccc}
\toprule
 & & Batch & Subset & Ours & Flat & LinAttn \\
\midrule
\multirow{4}{*}{FWI}
 & Full & 27.79 & 28.07 & 28.08 & 26.67 & 26.24 \\
 & 30\% loss & 19.83 & 27.81 & \textbf{27.94} & 26.44 & 26.04 \\
 & 40\% loss & 19.34 & 27.89 & 27.91 & 26.53 & 26.02 \\
 & 50\% loss & 16.71 & 27.14 & \textbf{27.69} & 26.07 & 25.47 \\
\midrule
\multirow{4}{*}{PAT}
 & Full & 29.69 & 28.99 & \textbf{31.91} & 22.54 & 26.77 \\
 & 30\% loss & 27.17 & 28.93 & \textbf{31.73} & 22.54 & 26.66 \\
 & 40\% loss & 26.00 & 28.90 & \textbf{31.60} & 22.53 & 26.59 \\
 & 50\% loss & 24.32 & 28.86 & \textbf{31.52} & 22.53 & 26.56 \\
\midrule
\multicolumn{2}{l}{LPIPS (PAT, full)} & 0.1065 & 0.1172 & \textbf{0.0870} & 0.2121 & 0.1553 \\
\multicolumn{2}{l}{State growth} & $\propto N$ & $\propto N$ & const. & const. & const. \\
\multicolumn{2}{l}{$O(1)$ revoke} & no & no & yes & yes & yes \\
\bottomrule
\end{tabular}
\caption{Reconstruction quality (PSNR, dB) under streaming arrival, with each architecture's streaming properties. Batch: attention fusion following our earlier system \citep{yuan2026two}, trained on complete observations; Subset: the same fusion trained on our arrival distribution; Flat: sum-pooling ablation (1{,}024-dimensional accumulator on PAT, 512 on FWI); LinAttn: linear attention at matched state budget. Loss rows drop packets independently. Bold marks the best entry in each row; FWI full arrival and 40\% loss, where the subset-trained models differ by at most 0.02\,dB, are left unmarked.}
\label{tab:main}
\end{table}

\begin{figure}[t]
\centering
\includegraphics[width=\linewidth]{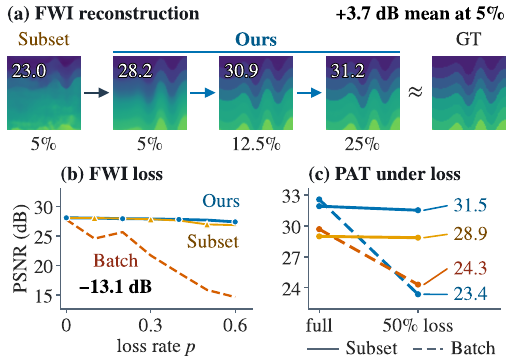}
\caption{Streaming stress tests. (a)~One FWI test sample from 5\% of
dimensions arrived (corner numbers: this sample's PSNR, dB;
$+3.7$\,dB: test-set mean gap). (b)~Batch-trained
attention collapses as the loss rate $p$ grows ($-$13.1\,dB at
$p{=}0.6$); both subset-trained models stay flat. (c)~PAT, fusion crossed
with training (solid: subset-trained, dashed: batch-trained; end
labels: PSNR at 50\% loss): loss robustness comes from training,
quality from the architecture.}
\label{fig:stress}
\end{figure}

Streaming breaks batch-trained attention: under 50\% loss it loses
5.4\,dB on PAT and 11.1\,dB on FWI (Table~\ref{tab:main},
Figure~\ref{fig:stress}b,c). Subset training removes
that failure mode, but on PAT it does not close the gap to the canvas,
which stays within 0.4\,dB of its full-arrival quality at the loss
rates of Table~\ref{tab:main}.

At full arrival the canvas matches the stronger attention baseline on FWI with a 30\% smaller fusion network, at 0.037 mean absolute error against 0.048 reported by \citet{deng2022openfwi} on the same split and normalization. On PAT it leads batch- and
subset-trained attention by 2.2 and 2.9\,dB, with a
quarter lower LPIPS than the latter. Across three seeds per model the lead is
2.8\,$\pm$\,0.4\,dB at full arrival and 2.5\,$\pm$\,0.5\,dB under
50\% loss, and the canvas itself varies by 0.05\,dB. 

On FWI, the canvas's lead over subset-trained attention is largest early in the stream, 3.7\,dB at 5\% arrival (Figure~\ref{fig:stress}a): each contribution is placed in the image
on its own, so a few packets fix structure in the regions
their nodes observe, while joint attention must infer that structure
from the whole arrival set. On PAT at 12.5\% arrival, each node's first
slice, the canvas exceeds both attention baselines at
full arrival (30.9 versus 29.7 and 29.0\,dB), and on 512 test samples
a frozen segmenter finds the skin line at 0.964 IoU, against 0.971 with every packet received; the remaining packets add finer structure, raising vessel IoU from 0.787 to 0.834.

Round-robin arrival gives every node a slice by this point; the simulated channel does not. On its arrival sets, 4.1\,s into the stream, when 12.8 of the 16 nodes have reported (23 packets on average), the canvas reaches 30.3\,dB, still above both baselines at full arrival. A model that waits for the complete stream
has no image for any sample before 36\,s.

\subsection{Operating the Stream}
\label{sec:cost_scale}
\label{sec:delivery}

Splitting the array into more nodes barely changes quality: regrouping the 1{,}024 transducers into 16 to 64 nodes moves either fusion by under 1.2\,dB. What grows with the node count is cost. The canvas spends 0.74\,ms on each packet's contribution and 3.3\,ms
on each requested image at every array size
(Figure~\ref{fig:method_cost}c). Cached attention decodes all latents
on request instead; at our 16 nodes it needs less total fusion time for
a few images, and its request latency keeps pace up to 256 nodes
(3.4--3.5\,ms). Beyond that its measured decode time reaches 7.2\,ms at 1{,}024 nodes and 223\,ms at 16{,}384, while the canvas keeps latency and state fixed (Figure~\ref{fig:method_cost}c,d).

\begin{figure}[t]
\centering
\includegraphics[width=\linewidth]{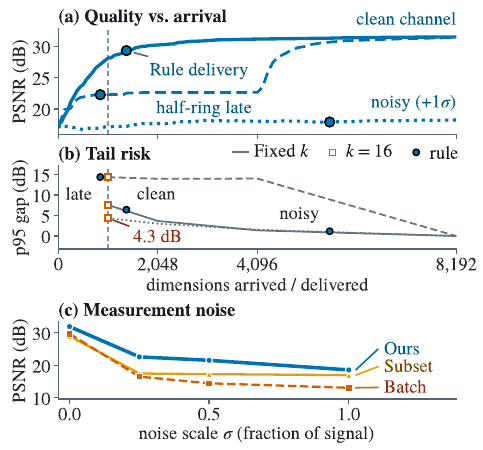}
\caption{Operating the stream (PAT). (a)~Mean quality versus
arrival on a clean channel (512 test samples), under signal-scale noise on every
waveform ($+1\sigma$: $\sigma{=}1$), and with a half-ring outage whose silent half arrives late (256 each);
circles mark where the stopping rule first delivers on average.
(b)~Shortfall at delivery (95th-percentile gap to the final image)
for the rule (circles, labeled by channel) and for fixed budgets
(squares at 16 packets; grey lines sweep the budget). (c)~The same noise
model at varying $\sigma$ on the full test set.}
\label{fig:earlystop}
\end{figure}

Because a render costs the same at any array size, the receiver can afford one after every packet and time its first delivery by how much the image still changes. From the empty canvas to full arrival, expected quality rises on all three channels of Figure~\ref{fig:earlystop}a (clean, noisy, and half-ring outage), and on the clean and late-outage channels every individual trajectory gains at least 4.8\,dB. Where the curve levels off varies from sample to sample: the median sample reaches 24\,dB in 8 packets and 30\,dB in 23, with a long tail, so a fixed packet budget needs offline calibration. Instead, a stopping
rule compares each new render with the one two packets
earlier and delivers once their structural dissimilarity
\citep{wang2004image} has stayed below a threshold
($1-\mathrm{SSIM} < 3{\times}10^{-3}$) for three consecutive
checks. It needs no ground truth or channel model.

We use one threshold for all three channels (Figure~\ref{fig:earlystop}a,b).
On the clean channel the rule delivers after 21.9 packets on average,
within five packets of a hindsight oracle at the same quality. Under
signal-scale measurement noise it waits for 87 packets and comes
within 0.2\,dB of the final value, whereas a fixed budget of 16
packets stops mid-climb there with a
95th-percentile shortfall of 4.3\,dB. On FWI the rule delivers at 28.1
of 40 packets, within 0.2\,dB of final quality.

The rule detects a plateau, and a plateau need not mean that the
data are complete. On the half-ring outage, whose silent half arrives late, it
delivers at 13.5 packets, 9.2\,dB below the final image. Delivery does not close the stream: when late packets change the image, the rule re-arms at the same threshold and fires again once the image settles. In 98\% of half-ring sessions it issues an
updated delivery, the last within 1.0\,dB of the final image on
average.

\subsection{What Training Repairs, What Architecture Sets}
\label{sec:ablation}

Figure~\ref{fig:stress}c crosses fusion with training on PAT. Subset
training prevents the collapse in either architecture, and at full
arrival the canvas leads attention under both training protocols; the
batch-trained canvas reaches the highest score of all, 32.6\,dB.

Additivity alone does not explain the margin. The flat sum of Table~\ref{tab:main}, Deep Sets \citep{zaheer2017deep} applied to packets, keeps the additive update
and all four streaming properties but accumulates in a flat vector,
at matched capacity on PAT (32.2M versus 33.6M). Just as stable
under loss, it trails the canvas by 9.4\,dB with 2.4 times its LPIPS (1.4\,dB on FWI).

Nor is the
margin a matter of state capacity, a known requirement of
sum-decomposition \citep{wagstaff2019limitations}. A linear-attention
variant \citep{katharopoulos2020transformers} keeps the same
running-sum algebra in a state of matched size without an image layout, within 0.5\% of the canvas's size in both domains,
under the identical protocol. It too is stable under loss, but it stays
below both attention baselines at full arrival in either domain. With
additivity, budget, and streaming properties matched, what remains is
the layout: whether the state is indexed by image position. Figure~\ref{fig:algebra}c shows what is lost: the flat sum drops both vessels and linear attention the smaller one, and a frozen segmenter finds linear attention's vessels at 0.525 IoU against 0.834 for the canvas.

Both ablations must invent their own addressing: the flat sum
superposes every packet in one vector, and linear attention writes to
learned keys that fixed queries retrieve. The canvas supplies the coordinates instead. Learned
contributions show this: a packet's $\delta$ concentrates near the
interior region its own node observes (Figure~\ref{fig:method_cost}a).
That placement has to be learned. Splatting each contribution at its
node's boundary position on the ring instead, with encoder, renderer, and
state size matched, costs 9.2\,dB. The weight canvas $P$ adds a
further margin: rendering from $H$ alone costs 1.35\,dB at full
arrival and 1.85\,dB under 50\% loss. Of the additive
states tested, only the image-aligned canvas matches joint fusion.

\subsection{Structured Outages and Corrupted Measurements}

In Figure~\ref{fig:earlystop}a the late half of the ring eventually
supplies the missing views. When they never arrive, where measurements
are missing matters more than how many (Table~\ref{tab:ood}): a silent arc removes a whole range of viewing angles; scattered losses do not. Independent loss at $p{=}0.5$ withholds as many packets as silencing half the nodes at random, yet costs either fusion about 4\,dB less, because slicing turns a lost packet into a partial node rather than a missing one. With half the nodes silent, the canvas leads by 2.7\,dB when the silence is scattered across the ring and trails by 1.8\,dB when it is one contiguous arc. A contribution is computed
without reference to the arrival set, so filling a silent region falls
to the renderer, which reads the accumulated weights $P$ but was not trained on such gaps; attention instead conditions each weight on
what is absent from the arrival set.

\begin{table}[t]
\centering
\small
\setlength{\tabcolsep}{3.5pt}
\begin{tabular}{lcccc}
\toprule
 & \multicolumn{2}{c}{Subset training} & \multicolumn{2}{c}{Augmented} \\
\cmidrule(lr){2-3} \cmidrule(lr){4-5}
Arrival pattern & Ours & Attn & Ours & Attn \\
\midrule
Half nodes silent, scattered & 27.47 & 24.80 & \textbf{28.45} & 26.68 \\
Half nodes silent, contiguous & 22.48 & 24.30 & \textbf{29.44} & 27.58 \\
Even slices only & \textbf{31.60} & 28.90 & 30.60 & 28.28 \\
1 random slice/node & \textbf{29.52} & 28.51 & 28.54 & 28.03 \\
i.i.d. $p{=}0.5$ & \textbf{31.53} & 28.88 & 30.44 & 28.27 \\
\midrule
Full (no loss) & \textbf{31.91} & 28.99 & 31.20 & 28.42 \\
\bottomrule
\end{tabular}
\caption{PSNR (dB) under arrival patterns that subset training does not sample explicitly (PAT), with full-arrival references in the bottom row. The first two rows silence half the nodes, chosen at random or as one contiguous arc; i.i.d. $p{=}0.5$ lies inside the training range and serves as a control. Augmented training, for both models, widens the sampled arrival density and adds structured outages. Means over five realizations.}
\label{tab:ood}
\end{table}

Contiguous outages are, however, something training can cover:
including them in augmented training turns the deficit into a 1.9\,dB
lead, at a cost of at most 1.1\,dB on the other rows, and under that
protocol the canvas leads attention on every row of the table. Augmented training thus suits deployments where contiguous outages are expected. 

Measurement noise separates the architectures further (Figure~\ref{fig:earlystop}c). In one run with Gaussian noise at a quarter of the
signal scale, the canvas holds 22.6\,dB against 16.5 for batch-trained
and 17.5 for subset-trained attention; across three training seeds its
lead over subset-trained attention is 4.2\,$\pm$\,0.8\,dB. Linear
attention, with the same running-sum algebra, reaches only 15.5\,dB,
while the canvas has the best PSNR and LPIPS at every noise level we test. We attribute this to the
image-aligned sum, in which independent contributions average
zero-mean noise at each image location. Spread perturbations thus favor
the averaging sum and concentrated ones favor reweighting: attention's reweighting suppresses a single bad
packet, while the canvas absorbs it in full and clears it with one
subtraction once it is flagged.

\section{Conclusion}

Learned reconstruction waits for a complete observation set, and the
additive canvas removes that wait. Its update rule provides the
streaming properties: constant-time absorption, exact revocation of
any retained packet, and a state and per-image cost that stay flat as
the array grows. Its image-aligned accumulator provides the quality,
matching or exceeding attention fusion at every arrival fraction and random loss rate tested. When each packet's contribution is computed on its own and placed on
a grid indexed by image position, the fusion state becomes an interface: a system can
add, subtract, render, and revise a delivery at any moment without retraining, and
reconstruction becomes anytime along the observation axis.

\section*{Acknowledgments}
This work was supported in part by the National Science Foundation
under Award 2513431 and by the Commonwealth Cyber Initiative (CCI) under grant HS-2Q26-046.
This project was supported by
resources provided by the Office of Research Computing at George Mason
University (URL: \url{https://orc.gmu.edu}) and funded in part by
grants from the National Science Foundation (Award Number 2018631).

\bibliography{references}

\appendix
\setcounter{secnumdepth}{2}

\section{Data and Models}
\label{app:models}

\subsection{Datasets and Preprocessing}

\paragraph{FWI (CurveVel-A, OpenFWI).}
We use the CurveVel-A family of OpenFWI \citep{deng2022openfwi} under the
benchmark's own partition: the first 48 files (24{,}000 samples) train and the
remaining 12 files (6{,}000 samples) test. Inputs are five-source seismic
gathers over 70 receivers; targets are $70\times70$ velocity fields, with labels
min--max normalized to $[-1,1]$ at the benchmark's default scale. The
70-receiver line is partitioned into five contiguous nodes of 14 receivers;
each node encodes its own traces across all sources.

\paragraph{PAT (SCD, OADAT).}
We use the simulated cylinders dataset (SCD) of OADAT \citep{ozdemir2023oadat}:
20{,}000 samples under the dataset's official partition, of which 14{,}000
train and 1{,}000 are held out for validation; the 5{,}000-sample test split
begins at index 15{,}000. Raw signals are cropped to the time window
$[608, 1504)$, 896 samples covering the arrival window of the imaged region,
and stored in half precision. A virtual ring of 1{,}024 transducers is
partitioned into 16 nodes of 64 contiguous channels. Targets are
$256\times256$ initial-pressure images.

\paragraph{Packets.}
A latent $z_j \in \mathbb{R}^{512}$ is cut into $S=8$ contiguous slices of 64
dimensions. A packet is one (node, slice) pair: 40 packets per FWI sample
(2{,}560 latent dimensions) and 128 per PAT sample (8{,}192).

\subsection{Architecture Specification}
\label{app:arch}

\paragraph{Per-node encoders.}
Each node has its own encoder; encoder weights are not shared across nodes.
On PAT the 16 encoders are implemented together as a grouped convolution
(46.0M parameters in total, about 2.9M per node), on FWI as five separate
encoders (14.4M in total). The encoders are identical across all fusions we
compare, so encoder parameters grow with $N$ in the same way for each of them;
only the fusion network differs.

\paragraph{Contribution network $\varphi$.}
Shared across all nodes and all slices. A slice $z_j[s] \in \mathbb{R}^{64}$ is
projected linearly to 512 dimensions, added to a learned slice-identity
embedding ($8\times512$), and passed through a residual adapter
($512\rightarrow128\rightarrow512$, GELU). The result is concatenated with the
node's 512-dimensional sinusoidal position code and fused by
$1024\rightarrow768\rightarrow512$ with LayerNorm and GELU at each stage. A
linear layer expands to $512\times3\times3$, which is bilinearly resized to the
canvas grid and refined by two $3\times3$ convolutions with GroupNorm(32) and
GELU, giving a $C\times h\times w$ map with $C=256$. Two $1\times1$
convolutions read out content and weight:
$\mu = \tanh(\cdot)\odot\gamma_s$ with a per-slice learned scale $\gamma_s$,
and $\lambda = \mathrm{softplus}(\cdot)$. The contribution is
$\delta = \lambda\mu$, so a packet's content is bounded and its weight is
positive.

\paragraph{Canvas and renderer $\rho$.}
The canvas grid is $8\times8$ on PAT and $7\times7$ on FWI, with $C=256$
channels. The state is initialized to a learned prior canvas $H_0$ and a
learned $P_0 = \mathrm{softplus}(\cdot) + 0.05$, so the read-out denominator
never vanishes, even on the empty arrival set. The renderer receives $H/P$ and
$P$, applies self-attention across the cells of the fixed canvas, and then
upsamples to the target resolution with convolution and PixelShuffle stages
(GroupNorm throughout), with skip connections from the canvas. Because
attention is computed inside the canvas, its cost is set by the canvas size
and not by $N$ or $|A|$.

\paragraph{Arrival map (FWI only).}
On FWI the renderer additionally reads a $3\times7\times7$ map of which slices
have arrived, mapped onto canvas columns by receiver overlap: one channel for the arrived fraction over all slices and two for the first and second halves of the slices. It is
a deterministic function of the arrival-set bitmap ($N\times S = 40$ bits), is
fixed-size, and is additive in the same sense as the canvas, so a packet's
effect on it is added on absorption and subtracted on revocation. The PAT model
does not use it: the ring is omnidirectional, so every node's segment bears on
the whole image and a per-column summary carries no information there. Retained
state is therefore $2\times256\times8\times8 = 32{,}768$ dimensions on PAT and
$2\times256\times7\times7 + 3\times7\times7 = 25{,}235$ on FWI.

\paragraph{Additive-state ablations.}
The flat accumulator replaces the spatial canvas with a single pooled vector
(1{,}024 dimensions on PAT, 512 on FWI) that is spatialized only at read-out,
keeping $\varphi$, the encoders, the arrival-state sampling and the additive
update identical. The linear-attention variant
\citep{katharopoulos2020transformers} accumulates running sums of keyed values
and a normalizer, with no spatial index, at a matched budget (32{,}896 dimensions on
PAT, 25{,}186 on FWI) and is read through fixed queries onto the same grid and
renderer. Both keep the additive streaming algebra; they differ from the canvas
in whether the state is indexed by image position.

\subsection{Training Protocol}
\label{app:training}

\paragraph{Arrival-state sampling.}
Every training step supervises the same network under three arrival states: the
full set and two partial sets, with the per-state losses summed at equal
weight. Each partial set is drawn, with equal probability, either as a prefix
of random length $\ell_j \in \{0,\dots,S\}$ on every node independently, or by
keeping each packet independently with a probability drawn uniformly from
$[0.3, 0.8]$; an empty draw is replaced by a single random packet. The
subset-trained attention baseline is trained on the identical distribution
with absent packets zero-filled. Batch-trained variants see only the full set.
The augmented protocol of Table~\ref{tab:ood} widens the keep-probability range
to $[0.05, 0.9]$ and, with probability 0.3, replaces a partial set with a
structured outage: a contiguous arc of half the nodes silent, or a random half
of the nodes silent.

\paragraph{Optimization.}
The objective is an equally weighted sum of $\ell_1$ and $\ell_2$ image losses,
optimized with AdamW under a linear warmup and exponential decay. Models within
a domain share the same schedule, each trained to convergence at its own best
learning rate. On PAT all models train for 250 epochs at batch size 16.

\subsection{Computing Environment}

Training and evaluation ran on single GPUs of a Slurm cluster: NVIDIA A100
(40 and 80\,GB), H100, and B200 (180\,GB) nodes, one GPU per run with 8 CPU
workers. Software: Rocky Linux 8.10 (kernel 4.18), Python 3.12, PyTorch 2.10.0
with CUDA 12.8, torchvision 0.25.0, NumPy 2.3.5, SciPy 1.17.1, h5py 3.16.0,
scikit-image 0.26.0, LPIPS 0.1.4. Latencies are measured on one A100-80GB at
batch size one as forward computation with device synchronization (CUDA
events, median after warm-up).

\section{Evaluation Protocol}

\paragraph{Splits and repetitions.}
Unless a smaller subset is stated, reported numbers use the full test split of
each benchmark: 6{,}000 samples on FWI and 5{,}000 on PAT. Stochastic arrival conditions are averaged over three
arrival realizations for the main table and the anytime curves, and five for the
out-of-distribution table. Realizations are drawn from seed 0 and shared across models, so every model sees the identical arrival sets; each realization is one arrival set, applied to every test sample. On FWI, which has only the official training and test splits, we follow the
OpenFWI reference implementation and keep the checkpoints with the lowest loss
and the highest SSIM on the test split; on PAT the highest-SSIM checkpoint is
selected on the held-out validation split. Table~\ref{tab:main}
reports, per cell, the best of the saved checkpoints (on FWI: lowest loss,
highest SSIM, last; on PAT: highest SSIM, last); curves and the appendix
studies use the highest-SSIM checkpoint.

\paragraph{Metrics.}
PSNR is computed on images normalized to $[0,1]$ with peak~1. SSIM uses an
$11\times11$ Gaussian window ($\sigma=1.5$) on the same range
\citep{wang2004image}. LPIPS uses the AlexNet backbone of
\citet{zhang2018unreasonable} on inputs replicated to three channels and mapped
to $[-1,1]$. The downstream segmenter is a U-Net trained once on ground-truth images (the first 4{,}000 training samples) and then frozen, so it is never retrained per condition; vessel and skin IoU are computed against the dataset's annotation maps.

\paragraph{Back-projection anchor.}
The PAT anchor is the dataset's own back-projection reconstruction
\citep{ozdemir2023oadat}, normalized per sample by its positive maximum and
clipped to $[0,1]$, evaluated on the same 5{,}000-sample test split.

\section{Complete Metric Tables}

Tables~\ref{tab:supp_psnr}--\ref{tab:supp_rmse} give four pixel metrics for
every cell of Table~\ref{tab:main}. Bold marks the best entry of each row; as
in the main text, FWI full arrival and 40\% loss in PSNR are left unmarked.

\begin{table}[!htb]
\centering
\small
\setlength{\tabcolsep}{2.5pt}
\begin{tabular}{llccccc}
\toprule
\multicolumn{2}{l}{} & Batch & Subset & Ours & Flat & LinAttn \\
\midrule
\multirow{4}{*}{FWI}
 & Full & 27.79 & 28.07 & 28.08 & 26.67 & 26.24 \\
 & 30\% loss & 19.83 & 27.81 & \textbf{27.94} & 26.44 & 26.04 \\
 & 40\% loss & 19.34 & 27.89 & 27.91 & 26.53 & 26.02 \\
 & 50\% loss & 16.71 & 27.14 & \textbf{27.69} & 26.07 & 25.47 \\
\midrule
\multirow{4}{*}{PAT}
 & Full & 29.69 & 28.99 & \textbf{31.91} & 22.54 & 26.77 \\
 & 30\% loss & 27.17 & 28.93 & \textbf{31.73} & 22.54 & 26.66 \\
 & 40\% loss & 26.00 & 28.90 & \textbf{31.60} & 22.53 & 26.59 \\
 & 50\% loss & 24.32 & 28.86 & \textbf{31.52} & 22.53 & 26.56 \\
\bottomrule
\end{tabular}
\caption{PSNR (dB), higher is better (as Table~\ref{tab:main}).}
\label{tab:supp_psnr}
\end{table}

\begin{table}[!htb]
\centering
\small
\setlength{\tabcolsep}{2.5pt}
\begin{tabular}{llccccc}
\toprule
\multicolumn{2}{l}{} & Batch & Subset & Ours & Flat & LinAttn \\
\midrule
\multirow{4}{*}{FWI}
 & Full & 0.8916 & 0.8952 & \textbf{0.8970} & 0.8651 & 0.8529 \\
 & 30\% loss & 0.7356 & 0.8912 & \textbf{0.8944} & 0.8597 & 0.8474 \\
 & 40\% loss & 0.7345 & 0.8924 & \textbf{0.8941} & 0.8624 & 0.8477 \\
 & 50\% loss & 0.6259 & 0.8759 & \textbf{0.8906} & 0.8498 & 0.8344 \\
\midrule
\multirow{4}{*}{PAT}
 & Full & 0.9743 & 0.9729 & \textbf{0.9805} & 0.9634 & 0.9673 \\
 & 30\% loss & 0.9625 & 0.9728 & \textbf{0.9801} & 0.9633 & 0.9667 \\
 & 40\% loss & 0.9534 & 0.9727 & \textbf{0.9798} & 0.9632 & 0.9660 \\
 & 50\% loss & 0.9420 & 0.9726 & \textbf{0.9796} & 0.9630 & 0.9657 \\
\bottomrule
\end{tabular}
\caption{SSIM, higher is better.}
\label{tab:supp_ssim}
\end{table}

\begin{table}[!htb]
\centering
\small
\setlength{\tabcolsep}{2.5pt}
\begin{tabular}{llccccc}
\toprule
\multicolumn{2}{l}{} & Batch & Subset & Ours & Flat & LinAttn \\
\midrule
\multirow{4}{*}{FWI}
 & Full & 0.0187 & \textbf{0.0182} & 0.0183 & 0.0249 & 0.0281 \\
 & 30\% loss & 0.0807 & 0.0190 & \textbf{0.0187} & 0.0261 & 0.0290 \\
 & 40\% loss & 0.0802 & 0.0188 & \textbf{0.0187} & 0.0256 & 0.0292 \\
 & 50\% loss & 0.1165 & 0.0232 & \textbf{0.0198} & 0.0281 & 0.0324 \\
\midrule
\multirow{4}{*}{PAT}
 & Full & 0.0058 & 0.0063 & \textbf{0.0044} & 0.0133 & 0.0083 \\
 & 30\% loss & 0.0085 & 0.0063 & \textbf{0.0045} & 0.0133 & 0.0085 \\
 & 40\% loss & 0.0103 & 0.0064 & \textbf{0.0045} & 0.0133 & 0.0086 \\
 & 50\% loss & 0.0129 & 0.0064 & \textbf{0.0046} & 0.0133 & 0.0087 \\
\bottomrule
\end{tabular}
\caption{Mean absolute error on $[0,1]$, lower is better. OpenFWI reports errors on $[-1,1]$, where they are twice these values (canvas at full arrival: 0.037).}
\label{tab:supp_mae}
\end{table}

\begin{table}[!htb]
\centering
\small
\setlength{\tabcolsep}{2.5pt}
\begin{tabular}{llccccc}
\toprule
\multicolumn{2}{l}{} & Batch & Subset & Ours & Flat & LinAttn \\
\midrule
\multirow{4}{*}{FWI}
 & Full & 0.0433 & 0.0420 & \textbf{0.0418} & 0.0489 & 0.0512 \\
 & 30\% loss & 0.1179 & 0.0432 & \textbf{0.0425} & 0.0502 & 0.0524 \\
 & 40\% loss & 0.1152 & 0.0428 & \textbf{0.0426} & 0.0496 & 0.0525 \\
 & 50\% loss & 0.1559 & 0.0465 & \textbf{0.0438} & 0.0524 & 0.0561 \\
\midrule
\multirow{4}{*}{PAT}
 & Full & 0.0365 & 0.0396 & \textbf{0.0284} & 0.0833 & 0.0520 \\
 & 30\% loss & 0.0474 & 0.0398 & \textbf{0.0290} & 0.0833 & 0.0526 \\
 & 40\% loss & 0.0537 & 0.0400 & \textbf{0.0294} & 0.0833 & 0.0530 \\
 & 50\% loss & 0.0649 & 0.0401 & \textbf{0.0297} & 0.0833 & 0.0531 \\
\bottomrule
\end{tabular}
\caption{Root mean square error on $[0,1]$, lower is better.}
\label{tab:supp_rmse}
\end{table}

\section{Variation Across Training Seeds and Test Samples}
\label{app:variance}

\paragraph{Training seeds.}
We retrained the PAT canvas and subset-trained attention with two further seeds
each, using the identical recipe, and evaluated all six models with their best
validation-SSIM checkpoint (Table~\ref{tab:seeds}). The canvas leads in every
seed pair and every condition: by $2.76 \pm 0.44$\,dB at full arrival (smallest
pair $+2.26$), $2.50 \pm 0.53$\,dB under 50\% loss (smallest $+1.91$), and
$4.20 \pm 0.79$\,dB under noise at $\sigma{=}0.25$ (smallest $+3.74$). The
canvas itself is stable across seeds, varying by 0.05\,dB at full arrival and
0.12\,dB under 50\% loss; subset-trained attention varies by about 0.4\,dB. At
full arrival the canvas's LPIPS is 0.088, 0.088 and 0.088 across seeds, against
0.118, 0.110 and 0.120 for subset-trained attention.

\begin{table}[!htb]
\centering
\small
\setlength{\tabcolsep}{2.6pt}
\begin{tabular}{llcccc}
\toprule
Condition & & Seed 0 & Seed 1 & Seed 2 & Mean $\pm$ sd \\
\midrule
\multirow{3}{*}{Full} & Canvas & 31.91 & 31.80 & 31.89 & $31.87 \pm 0.05$ \\
 & Subset & 28.99 & 29.54 & 28.79 & $29.10 \pm 0.39$ \\
 & Margin & $+2.92$ & $+2.26$ & $+3.10$ & $+2.76 \pm 0.44$ \\
\midrule
\multirow{3}{*}{50\% loss} & Canvas & 31.52 & 31.39 & 31.64 & $31.51 \pm 0.12$ \\
 & Subset & 28.86 & 29.48 & 28.70 & $29.01 \pm 0.41$ \\
 & Margin & $+2.66$ & $+1.91$ & $+2.93$ & $+2.50 \pm 0.53$ \\
\midrule
\multirow{3}{*}{$\sigma{=}0.25$} & Canvas & 22.60 & 23.14 & 21.02 & $22.26 \pm 1.10$ \\
 & Subset & 17.48 & 19.41 & 17.27 & $18.05 \pm 1.18$ \\
 & Margin & $+5.12$ & $+3.74$ & $+3.75$ & $+4.20 \pm 0.79$ \\
\bottomrule
\end{tabular}
\caption{PAT, three training seeds per model (PSNR, dB; sample standard
deviation). Subset: subset-trained attention. Margins are paired by seed.
Seed~0 is the model of the main text.}
\label{tab:seeds}
\end{table}

\paragraph{Test samples.}
For the margins between the canvas and the attention baselines, a paired
bootstrap over test samples (each sample's PSNR first averaged over the three
arrival realizations; 10{,}000 resamples) gives the 95\% intervals of
Table~\ref{tab:bootstrap}. On PAT every interval is within $\pm0.07$\,dB of its
mean and the canvas is better on 92--100\% of individual samples. On FWI the
gains at 5\% arrival and at 30\% and 50\% loss are separated from zero, while
40\% loss is a tie, as is full arrival, where the two models differ by
0.01\,dB; Table~\ref{tab:main} marks them accordingly.

\begin{table}[!htb]
\centering
\small
\setlength{\tabcolsep}{3pt}
\begin{tabular}{llccc}
\toprule
 & Condition, versus & Mean & 95\% interval & Better \\
\midrule
\multirow{9}{*}{PAT}
 & Full, subset & $+2.92$ & $[+2.87, +2.98]$ & 95.7\% \\
 & Full, batch & $+2.22$ & $[+2.17, +2.27]$ & 92.4\% \\
 & 30\% loss, subset & $+2.80$ & $[+2.75, +2.85]$ & 95.2\% \\
 & 30\% loss, batch & $+4.56$ & $[+4.51, +4.61]$ & 99.7\% \\
 & 40\% loss, subset & $+2.71$ & $[+2.65, +2.76]$ & 95.2\% \\
 & 40\% loss, batch & $+5.60$ & $[+5.54, +5.66]$ & 100\% \\
 & 50\% loss, subset & $+2.66$ & $[+2.61, +2.71]$ & 94.9\% \\
 & 50\% loss, batch & $+7.20$ & $[+7.14, +7.26]$ & 100\% \\
 & $\sigma{=}0.25$, subset & $+5.12$ & $[+5.06, +5.18]$ & 99.7\% \\
\midrule
\multirow{4}{*}{FWI}
 & 5\% arrival, subset & $+3.68$ & $[+3.63, +3.74]$ & 99.0\% \\
 & 30\% loss, subset & $+0.13$ & $[+0.09, +0.16]$ & 53.6\% \\
 & 40\% loss, subset & $+0.02$ & $[-0.02, +0.06]$ & 50.7\% \\
 & 50\% loss, subset & $+0.55$ & $[+0.52, +0.59]$ & 64.9\% \\
\bottomrule
\end{tabular}
\caption{Paired bootstrap of the canvas's margin over an attention baseline
(PSNR, dB; seed-0 models). ``Better'': share of test samples on which the
canvas scores higher.}
\label{tab:bootstrap}
\end{table}

\section{What Each Part of the Canvas Contributes}
\label{app:parts}

\subsection{The Weight Canvas $P$}

To isolate $P$, we trained a variant whose renderer reads $H$ alone: $P$ is
neither divided out nor passed to the renderer, which receives a constant map in
its place. Everything else, including the parameter count, seed and recipe, is
identical to the PAT canvas. Table~\ref{tab:nodiv} shows that $P$ adds
1.35\,dB at full arrival and more where arrival sets vary in size: 1.85\,dB
under 50\% loss and 1.71--2.09\,dB at 6.25--12.5\% arrival. Its role is to
keep the renderer's input on one scale whatever the number of packets
absorbed; with it, the canvas loses 0.39\,dB from full arrival to 50\% loss,
without it 0.89\,dB. The $H$-only canvas still exceeds subset-trained
attention on every seed (Table~\ref{tab:seeds}), so the margin over attention
comes mainly from where the state lives, with $P$ adding to it.

\begin{table}[!htb]
\centering
\small
\begin{tabular}{lccc}
\toprule
Condition & Canvas & $H$ only & Difference \\
\midrule
Full & 31.91 & 30.56 & $-1.35$ \\
50\% loss & 31.52 & 29.67 & $-1.85$ \\
$\sigma{=}0.25$ & 22.60 & 20.16 & $-2.44$ \\
12.5\% arrival & 30.86 & 29.15 & $-1.71$ \\
6.25\% arrival & 26.29 & 24.20 & $-2.09$ \\
3.1\% arrival & 21.47 & 20.96 & $-0.51$ \\
Empty set & 17.56 & 17.52 & $-0.04$ \\
\bottomrule
\end{tabular}
\caption{Removing the weight canvas (PAT, PSNR, dB; full test split; same
seed and recipe). LPIPS at full arrival: 0.088 with $P$, 0.102 without.}
\label{tab:nodiv}
\end{table}

\subsection{Where the Placement Comes From}

Taking each contribution's placement from the array geometry rather than
learning it costs 9.2\,dB. The comparison holds everything else fixed: the
splat variant shares the per-node encoders, the renderer and the
$32{,}768$-dimensional state, keeps all four streaming properties, and passes
the same additive-identity checks as the canvas. Its $\varphi$ differs only in
the last step: instead of predicting a full contribution map, it predicts a
per-channel value and lays it down as a Gaussian centered at the node's position
on the transducer ring, with a learnable per-slice kernel width. Its decoder is
12\% smaller than the canvas decoder ($29.5$M versus $33.6$M), a fixed kernel
needing fewer parameters than a learned placement head.

Fixed placement reaches 22.69\,dB at full arrival against 31.91 for the canvas (best checkpoint, as in Table~\ref{tab:main}). On the validation-SSIM checkpoint of the curves it saturates early: 19.43\,dB at 3\% of the stream, 22.38 at 12.5\%, and 22.44 with everything delivered, while the canvas rises from a 17.56\,dB empty-canvas prior to 31.91. Fixed geometric placement learns something, but stops gaining
once an eighth of the stream has arrived: a waveform bears on the whole image,
so where its evidence belongs has to be learned.

\subsection{Slicing and Coverage}

Round-robin arrival at 12.5\% delivers each of the 16 nodes' first slice, so
every node is heard from and only latent depth is missing. To separate what
slicing contributes from what the fusion rule contributes, we retrained the
canvas with $S=1$, one packet per node, under the identical protocol; 12.5\%
arrival then means two nodes reporting.

At full arrival $S{=}1$ reaches 27.12\,dB against 31.91 for $S{=}8$. The two see
the same measurements there, so this 4.79\,dB is not a coverage effect:
sampling arrival sets from $2^{16}$ subsets rather than $2^{128}$ trains a
weaker model overall. At 12.5\% the gap is 9.49\,dB, of which roughly half
remains after subtracting that offset. Slicing helps most at the earliest
arrivals, and its advantage decays as the stream fills. Both fusions inherit
this property of the transmission scheme; the same-arrival comparison at 12.5\%
(canvas 30.86 against subset-trained attention 28.82 on the identical 16
packets) isolates the fusion rule's own contribution.

\section{Measurement Noise Across Additive States}
\label{app:noise}

Figure~\ref{fig:earlystop}c compares the canvas with the attention baselines
under Gaussian noise on every waveform. Table~\ref{tab:noise} adds the three
other additive states under the identical noise (the same noise draw for every
model at each $\sigma$). The noise margin is not a property of additivity:
linear attention keeps the same running-sum algebra at a matched state budget,
yet under noise it falls below subset-trained attention, while the canvas has
the highest PSNR and the lowest LPIPS of all six models at every noise level.
At $\sigma{=}0.25$ its LPIPS is 0.164, against 0.285 for the best of the other
five.

\begin{table}[!htb]
\centering
\small
\setlength{\tabcolsep}{1.3pt}
\begin{tabular}{lcccccccc}
\toprule
 & \multicolumn{4}{c}{PSNR (dB) at $\sigma$} & \multicolumn{4}{c}{LPIPS at $\sigma$} \\
\cmidrule(lr){2-5} \cmidrule(lr){6-9}
Model & 0 & .25 & .5 & 1 & 0 & .25 & .5 & 1 \\
\midrule
Canvas & \textbf{31.91} & \textbf{22.60} & \textbf{21.54} & \textbf{18.58} & \textbf{.088} & \textbf{.164} & \textbf{.187} & \textbf{.314} \\
Flat sum & 22.54 & 18.18 & 18.06 & 17.10 & .212 & .285 & .291 & .360 \\
Lin.\,attn & 26.71 & 15.50 & 15.40 & 15.38 & .155 & .451 & .489 & .503 \\
Splat & 22.44 & 18.11 & 17.99 & 17.76 & .219 & .320 & .324 & .338 \\
Subset attn & 28.99 & 17.48 & 17.29 & 16.98 & .118 & .366 & .387 & .431 \\
Batch attn & 29.69 & 16.52 & 14.47 & 13.10 & .108 & .392 & .502 & .564 \\
\bottomrule
\end{tabular}
\caption{PAT at full arrival under Gaussian waveform noise of scale $\sigma$
(a fraction of the standard deviation of the raw waveforms, computed over each batch of 32 test samples). The first four rows are additive
states. All models use their best validation-SSIM checkpoint. Table~\ref{tab:main} takes the best checkpoint per cell, so at $\sigma{=}0$ linear attention reads 26.71 here, not 26.77, and LPIPS differs by at most 0.002.}
\label{tab:noise}
\end{table}

\section{Channel Simulation and Quality on Its Arrival Sets}
\label{app:channel}

\subsection{Simulation}

Arrival times come from a per-node independent-link simulation whose
parameters are the values reported in the deployment studies cited in the main
text, with none fitted by us. Each node sends its 8 packets of 128 bytes (a
64-dimensional slice at 16 bits) in sequence over its own link, and a lost
packet is retransmitted after the timeout. Table~\ref{tab:channel} gives the
parameters and Table~\ref{tab:tfull} the completion statistics over 5{,}000
simulated sessions.

\begin{table}[!htb]
\centering
\small
\begin{tabular}{lccc}
\toprule
Channel & Rate (bps) & Loss & Timeout (s) \\
\midrule
Underwater acoustic & 500 & 0.20 & 10 \\
Long-range radio & 5500 & 0.10 & 2 \\
\bottomrule
\end{tabular}
\caption{Channel parameters, taken from the reported characteristics of
underwater acoustic telemetry and long-range low-power radio.}
\label{tab:channel}
\end{table}

\begin{table}[!htb]
\centering
\small
\begin{tabular}{cccc}
\toprule
Nodes & Median to 12.5\% (s) & Median full (s) & p99 full (s) \\
\midrule
16 & 4.1 & 66.4 & 106.4 \\
64 & 4.1 & 86.4 & 116.4 \\
256 & 4.1 & 96.4 & 136.4 \\
1024 & 4.1 & 106.4 & 146.4 \\
\bottomrule
\end{tabular}
\caption{Underwater channel: the time to a fixed fraction of the packets stays
flat with array size, while the time to the last packet, set by the slowest
link, grows.}
\label{tab:tfull}
\end{table}

The main results use homogeneous links. Heterogeneity widens the gap further,
because the slowest link sets completion time: with a persistent per-node
link-quality factor drawn log-normally with scale $\sigma$,
Table~\ref{tab:sigma} shows median completion time rising with $\sigma$ at both array sizes. The growth from 16 to 1{,}024 nodes is largest at $\sigma{=}0.6$ and smaller at $\sigma{=}0.9$, where the per-packet loss probability reaches its cap of 0.9 and even 16 nodes take about ten minutes.

\begin{table}[!htb]
\centering
\small
\begin{tabular}{cccc}
\toprule
$\sigma$ & $N{=}16$ (s) & $N{=}1024$ (s) & Growth \\
\midrule
0.0 & 66.4 & 106.4 & 1.60$\times$ \\
0.3 & 83.6 & 172.7 & 2.06$\times$ \\
0.6 & 156.0 & 1166.6 & 7.48$\times$ \\
0.9 & 593.4 & 1547.9 & 2.61$\times$ \\
\bottomrule
\end{tabular}
\caption{Sensitivity of median completion time to link heterogeneity
(underwater channel, 16 nodes and 1{,}024 nodes).}
\label{tab:sigma}
\end{table}

\subsection{Quality on the Channel's Own Arrival Sets}

The anytime curves of the main text use round-robin arrival, which gives every
node a slice before any node sends its second. The simulated channel does not:
links are independent, so at a given moment some nodes have delivered several
packets and others none. Table~\ref{tab:chanq} evaluates the PAT models on the
channel's own arrival sets (16 nodes, underwater channel, the $k$-th packet of a
node carrying slice $k$; three realizations over the 5{,}000 test samples).

Two seconds into the stream, with 12.8 packets from 12.8 nodes on average, the
canvas reaches 29.8\,dB. At 4.1\,s it reaches 30.3\,dB, above both attention
baselines given the complete stream (29.7 and 29.0\,dB), and by 16.4\,s it is
within 0.35\,dB of its own full-arrival value. A batch model, which waits for a
sample's last packet, produces no image for any sample before 36\,s and for
only 61\% of samples by the 66\,s median. Compared at the same packet count
with round-robin arrival, uneven coverage costs both subset-trained models a
similar amount (about 0.9\,dB at 16 packets), and the canvas keeps a margin
of 1.8--2.9\,dB over subset-trained attention at every time. Across the three
realizations, the mean at any time varies by at most 0.04\,dB for the canvas.

\begin{table}[!htb]
\centering
\small
\setlength{\tabcolsep}{2.6pt}
\begin{tabular}{rcccccc}
\toprule
Time & Packets & Nodes & Batch & Canvas & Subset & Batch \\
(s) & arrived & heard & ready & & attn & (zero-fill) \\
\midrule
2.0 & 12.8 & 12.8 & 0\% & \textbf{29.76} & 27.94 & 17.02 \\
4.1 & 23.0 & 12.8 & 0\% & \textbf{30.29} & 27.99 & 17.13 \\
8.2 & 37.8 & 12.8 & 0\% & \textbf{30.60} & 28.03 & 17.73 \\
12.0 & 45.6 & 15.4 & 0\% & \textbf{31.35} & 28.77 & 19.41 \\
16.4 & 64.9 & 15.4 & 0\% & \textbf{31.56} & 28.79 & 22.07 \\
26.4 & 93.0 & 15.9 & 0\% & \textbf{31.76} & 28.93 & 26.01 \\
36.4 & 111.0 & 16.0 & 0.3\% & \textbf{31.84} & 28.96 & 28.02 \\
46.4 & 120.6 & 16.0 & 6.2\% & \textbf{31.88} & 28.98 & 28.99 \\
66.4 & 126.9 & 16.0 & 61.1\% & \textbf{31.90} & 28.99 & 29.60 \\
106.4 & 128.0 & 16.0 & 99.3\% & \textbf{31.91} & 28.99 & 29.69 \\
\bottomrule
\end{tabular}
\caption{PAT on arrival sets of the simulated underwater channel (means over
5{,}000 test samples and three realizations; PSNR, dB). ``Batch ready'': share
of samples whose stream is complete, so that a batch model can produce an
image. The last column runs batch-trained attention on the incomplete set with
zero filling, for reference.}
\label{tab:chanq}
\end{table}

\section{Anytime Improvement}

The formulation requires expected quality to increase with the arrival set. On the empty set the renderer produces the learned prior: 17.50\,dB on PAT and 15.05\,dB on FWI, on the 512 and 200 test samples of this analysis (17.56\,dB on the full PAT test split, Table~\ref{tab:nodiv}). Over every sample and arrival order on the clean and outage
channels, the net gain from the empty canvas to full arrival is at least 4.79\,dB on FWI and 5.74\,dB on PAT. On the signal-scale noise channel the expected quality at full arrival is
again above the empty canvas, but the mean curve dips over the first few
packets, before enough independent contributions have accumulated to average
the noise down; further packets then add little, which is the regime the
stopping rule is designed for. Per-packet
differences need not be monotone, and the formulation does not require them to
be.

\section{Stopping Rule}
\label{app:stopping}

\subsection{Parameter Grid}

The rule delivers once $j$ consecutive renders, each compared against the render
$m$ packets earlier, change by less than $\tau$ in $1-\mathrm{SSIM}$. The
criterion compares renders with each other and never touches ground truth,
which is why it is stated in SSIM while quality is reported in PSNR.
Table~\ref{tab:grid} sweeps all $3\times3\times4 = 36$ settings on the three
channels. The ordering seen at the default setting, waiting longest on the noisy
channel and stopping earliest on the outage, holds strictly in 34 of the 36
settings; the two exceptions are at $m=4$ with the smallest $\tau$ and $j\le3$, where the clean and outage means fall within about one packet of each other.

\begin{table}[!htb]
\centering
\small
\setlength{\tabcolsep}{2.7pt}
\begin{tabular}{cccccccccc}
\toprule
& & & \multicolumn{3}{c}{Packets at delivery} & \multicolumn{3}{c}{Gap to final (dB)} \\
\cmidrule(lr){4-6} \cmidrule(lr){7-9}
$m$ & $j$ & $\tau$ & Clean & Noise & Outage & Clean & Noise & Outage \\
\midrule
1 & 2 & 0.0001 & 28.3 & 119.1 & 22.6 & 1.86 & 0.05 & 8.83 \\
1 & 2 & 0.0003 & 22.0 & 98.6 & 16.1 & 2.60 & 0.13 & 9.03 \\
1 & 2 & 0.001 & 17.2 & 70.6 & 11.8 & 3.62 & 0.18 & 9.17 \\
1 & 2 & 0.003 & 13.8 & 46.8 & 9.7 & 4.69 & 0.31 & 9.27 \\
1 & 3 & 0.0001 & 39.2 & 126.3 & 33.3 & 1.14 & 0.01 & 8.37 \\
1 & 3 & 0.0003 & 29.4 & 117.8 & 21.1 & 1.75 & 0.03 & 8.92 \\
1 & 3 & 0.001 & 22.2 & 94.0 & 14.1 & 2.55 & 0.16 & 9.11 \\
1 & 3 & 0.003 & 17.6 & 62.2 & 11.1 & 3.47 & 0.24 & 9.23 \\
1 & 5 & 0.0001 & 55.4 & 127.8 & 47.5 & 0.63 & 0.00 & 7.61 \\
1 & 5 & 0.0003 & 41.6 & 126.8 & 29.7 & 0.98 & 0.01 & 8.68 \\
1 & 5 & 0.001 & 31.2 & 119.0 & 19.5 & 1.51 & 0.03 & 9.02 \\
1 & 5 & 0.003 & 24.3 & 94.5 & 14.6 & 2.18 & 0.16 & 9.13 \\
2 & 2 & 0.0001 & 42.3 & 127.3 & 40.1 & 1.00 & 0.00 & 7.85 \\
2 & 2 & 0.0003 & 31.3 & 122.2 & 24.5 & 1.59 & 0.02 & 8.81 \\
2 & 2 & 0.001 & 23.2 & 101.1 & 15.5 & 2.43 & 0.13 & 9.08 \\
2 & 2 & 0.003 & 18.3 & 71.6 & 11.4 & 3.29 & 0.22 & 9.21 \\
2 & 3 & 0.0001 & 52.2 & 127.6 & 48.8 & 0.67 & 0.00 & 7.29 \\
2 & 3 & 0.0003 & 38.7 & 125.5 & 30.4 & 1.12 & 0.01 & 8.55 \\
2 & 3 & 0.001 & 28.4 & 112.7 & 18.9 & 1.75 & 0.05 & 9.01 \\
2 & 3 & 0.003 & 21.9 & 87.3 & 13.5 & 2.53 & 0.18 & 9.16 \\
2 & 5 & 0.0001 & 67.4 & 128.0 & 62.7 & 0.40 & 0.00 & 6.07 \\
2 & 5 & 0.0003 & 49.8 & 127.6 & 40.2 & 0.72 & 0.00 & 8.06 \\
2 & 5 & 0.001 & 36.4 & 124.3 & 24.1 & 1.20 & 0.01 & 8.86 \\
2 & 5 & 0.003 & 27.8 & 108.7 & 16.9 & 1.75 & 0.09 & 9.05 \\
4 & 2 & 0.0001 & 65.0 & 128.0 & 66.1$^{\dagger}$ & 0.46 & 0.00 & 5.56 \\
4 & 2 & 0.0003 & 47.1 & 127.6 & 43.2 & 0.81 & 0.00 & 7.65 \\
4 & 2 & 0.001 & 34.3 & 124.4 & 24.7 & 1.32 & 0.01 & 8.79 \\
4 & 2 & 0.003 & 26.2 & 107.7 & 16.4 & 1.95 & 0.11 & 9.08 \\
4 & 3 & 0.0001 & 72.7 & 128.0 & 73.0$^{\dagger}$ & 0.33 & 0.00 & 4.96 \\
4 & 3 & 0.0003 & 53.6 & 127.8 & 49.0 & 0.64 & 0.00 & 7.25 \\
4 & 3 & 0.001 & 38.3 & 126.0 & 28.6 & 1.10 & 0.01 & 8.59 \\
4 & 3 & 0.003 & 29.0 & 115.1 & 18.4 & 1.66 & 0.06 & 9.02 \\
4 & 5 & 0.0001 & 84.8 & 128.0 & 84.4 & 0.21 & 0.00 & 3.90 \\
4 & 5 & 0.0003 & 62.9 & 128.0 & 59.8 & 0.46 & 0.00 & 6.32 \\
4 & 5 & 0.001 & 44.9 & 127.0 & 35.3 & 0.84 & 0.01 & 8.26 \\
4 & 5 & 0.003 & 33.5 & 121.5 & 21.8 & 1.30 & 0.03 & 8.97 \\
\bottomrule
\end{tabular}
\caption{Stopping rule over its full parameter grid (PAT, 128 packets per
sample). $m$ is how many packets back each render is compared against and $j$
how many consecutive comparisons must fall below $\tau$; the main text uses
$m{=}2$, $j{=}3$, $\tau{=}3\times10^{-3}$, the row whose means are
21.9 / 87.3 / 13.5. $^{\dagger}$Settings where the clean and outage means fall
within about one packet.}
\label{tab:grid}
\end{table}

\subsection{Delivering Again After the First Delivery}

On the half-ring outage the silent half arrives late, so the rule's first
delivery comes on the plateau before it, 9.16\,dB below the final image. Since
delivering does not close the stream, we ran the same rule on after its first
delivery, with the threshold unchanged and a protocol fixed before looking at
the results: the rule re-arms when one comparison exceeds $\tau$, and issues an
updated delivery once three consecutive comparisons fall below $\tau$ again and
the image differs from the last delivered one by more than $\tau$.
Table~\ref{tab:redeliver} reports the outcome. On the half-ring outage, 98\% of
sessions receive an updated delivery; the first one after the silent half
begins to arrive comes at packet 78.7 on average, 1.55\,dB from the final image,
and the last one at packet 83.3, 0.98\,dB from it. On the clean channel the
rule mostly reports slow continued improvement, and 82\% of its updates are at
least as good as the delivery they replace. Under noise the first delivery is
already within 0.18\,dB of the final image, and later deliveries follow the
image as it fluctuates near that value.

\begin{table}[t]
\centering
\small
\setlength{\tabcolsep}{2.5pt}
\begin{tabular}{lccccc}
\toprule
 & Deliveries & Sessions & First gap & \multicolumn{2}{c}{Last delivery} \\
\cmidrule(lr){5-6}
Channel & per session & updated & (dB) & packet & gap (dB) \\
\midrule
Clean & 2.48 & 74.1\% & 2.53 & 39.2 & 0.99 \\
Noise & 3.26 & 76.0\% & 0.18 & 118.0 & 0.06 \\
Half-ring & 3.73 & 98.0\% & 9.16 & 83.3 & 0.98 \\
\bottomrule
\end{tabular}
\caption{The stopping rule left running after its first delivery (PAT,
default threshold). Gaps are to the final image, means over sessions.}
\label{tab:redeliver}
\end{table}

\section{Cost and Scale}
\label{app:cost}

\subsection{Image Latency and Retained State up to 16{,}384 Nodes}

Table~\ref{tab:latency} gives the measurements behind
Figure~\ref{fig:method_cost}c,d, on the PAT architecture (A100-80GB, batch size
one; timing does not depend on the weights). For the canvas, a packet is
absorbed when it arrives, and an image request costs one render of the
fixed-size state. For attention, latents are cached and an image request costs
one decode over all $N$ cached latents, the cheapest schedule for attention
when images are requested less often than packets arrive. The two match up to
256 nodes; beyond that the decode grows with the array, to 67 times the
render at 16{,}384 nodes, while the cache grows to 256 times the canvas. In exchange, the canvas computes each packet's contribution as it arrives,
0.74\,ms at every $N$.

\begin{table}[!htb]
\centering
\small
\setlength{\tabcolsep}{3pt}
\begin{tabular}{rcccc}
\toprule
 & \multicolumn{2}{c}{Request to image (ms)} & \multicolumn{2}{c}{Retained state (dims)} \\
\cmidrule(lr){2-3} \cmidrule(lr){4-5}
$N$ & Canvas & Attention & Canvas & Attention \\
\midrule
16 & 3.31 & 3.40 & 32{,}768 & 8{,}192 \\
64 & 3.31 & 3.39 & 32{,}768 & 32{,}768 \\
256 & 3.31 & 3.49 & 32{,}768 & 131{,}072 \\
1{,}024 & 3.31 & 7.16 & 32{,}768 & 524{,}288 \\
4{,}096 & 3.31 & 27.9 & 32{,}768 & 2{,}097{,}152 \\
16{,}384 & 3.31 & 223 & 32{,}768 & 8{,}388{,}608 \\
\bottomrule
\end{tabular}
\caption{Latency from an image request to the image and retained fusion state
as the array grows (PAT architecture, measured at every $N$).}
\label{tab:latency}
\end{table}

\subsection{Training Cost and Node Count}

Node granularity is a free parameter of the PAT setup: regrouping the 1{,}024
transducers into 8 to 64 nodes changes the number of encoders while the
measurements stay the same. Table~\ref{tab:traincost} lists parameters and
training time per epoch. Encoder parameters grow linearly with $N$, identically for both fusions. The canvas decoder does not depend on $N$; the attention decoder holds a learned embedding table for up to 128 node slots ($128\times512$ parameters, of which $N\times512$ are used, about 0.03M at $N{=}64$), so its size is fixed as well. Training time per epoch
grows with $N$ for the canvas, because every training step evaluates $\varphi$
on all $8N$ packets and renders three arrival states, whereas the attention
decoder makes one joint pass per state. This cost is paid once, in training;
at deployment the canvas's work per packet and per image remains independent
of $N$. Regrouping into 16 to 64 nodes changes quality by under 1.2\,dB for
either fusion.

\begin{table}[!htb]
\centering
\small
\setlength{\tabcolsep}{3pt}
\begin{tabular}{lrccc}
\toprule
Fusion & $N$ & Encoders & Decoder & Min / epoch \\
\midrule
Canvas & 8 & 23.0M & 33.6M & 4.4 \\
Canvas & 16 & 46.0M & 33.6M & 6.5 \\
Canvas & 32 & 92.1M & 33.6M & 11.7 \\
Canvas & 64 & 184.1M & 33.6M & 23.1 \\
Attention & 16 & 46.0M & 33.3M & 2.2 \\
Attention & 32 & 92.1M & 33.3M & 2.3 \\
Attention & 64 & 184.1M & 33.3M & 2.8 \\
\bottomrule
\end{tabular}
\caption{PAT training cost as the transducer ring is regrouped into $N$ nodes
(A100 minutes per epoch of 14{,}000 samples, batch size 16, including
validation).}
\label{tab:traincost}
\end{table}

\section{Out-of-Distribution Arrival Patterns}

The patterns of Table~\ref{tab:ood} are generated as follows, on PAT with 16
nodes and 8 slices per node.

\begin{itemize}\setlength{\itemsep}{.15em}
\item \textbf{Half nodes silent, scattered.} Eight of the 16 nodes, drawn at random for each realization, are silent for the whole session; the other eight
deliver all eight slices.
\item \textbf{Half nodes silent, contiguous.} A contiguous arc of eight nodes is
silent for the whole session; the other eight deliver all eight slices. This
withholds exactly as many packets as the scattered case and differs only in
where they sit.
\item \textbf{Even slices only.} Every node delivers its four even-indexed
slices.
\item \textbf{1 random slice/node.} Every node delivers a single slice, drawn
independently per node, so slice indices are not synchronized across nodes.
\item \textbf{i.i.d.\ $p{=}0.5$.} Each packet is dropped independently with
probability $0.5$. This lies inside the training density range and serves as a
control.
\end{itemize}

The augmented protocol (Appendix~\ref{app:training}) is applied identically to
both fusions and changes only the training distribution: the four streaming
properties hold by construction and are unaffected.

Two experiments involve a silent half of the ring and should be kept apart. In
Table~\ref{tab:ood} the silent arc never reports, so the session ends
incomplete. In Figure~\ref{fig:earlystop} the silent half arrives late, so the
session ends complete, and what the figure measures is when the rule delivers
on the plateau before that.

\end{document}